\documentclass{article}
\usepackage{spconf,amsmath,graphicx,hyperref, amssymb}
\usepackage{comment}
\usepackage{booktabs}
\usepackage{adjustbox}

\title{Investigating Necessity and Sufficiency of Multimodal Interaction in Music-QA LLMs via audioDIME}
\name{Flavio Ingenito, Luca Comanducci, Francesca Ronchini, Paolo Bestagini
}
\address{Dipartimento di Elettronica, Informazione e Bioingegneria, Politecnico di Milano, Italy}
\begin{document}
\ninept
\maketitle

\begin{abstract}
Audio LLMs have advanced music understanding, yet how they combine audio and text remains unclear, and standard attribution methods do not test whether attributed features are necessary or sufficient when perturbed. We adapt DIME to disentangle unimodal contributions from multimodal interactions in Qwen2.5-Omni-7B and AudioFlamingo3 on HumMusQA, and evaluate their necessity and sufficiency through masking. Across both models, audio’s unimodal contribution is often sufficient but rarely necessary, whereas interaction features have substantially higher necessity and, under complete input, approach text contributions. These results suggest that audio primarily influences predictions through its interaction with the question rather than as an independent decision signal.
\end{abstract}


\section{Introduction}
\label{sec:intro}

Large language models have achieved remarkable progress by combining information from multiple modalities, including text, audio, and images~\cite{chu2023qwen, liu2024music, deng2024musilingo, tang2024salmonn, zhan2024anygpt}. However, it remains unclear how multimodal models combine these inputs when producing a prediction.

Explainable Artificial Intelligence (XAI) aims to make neural networks more interpretable~\cite{samek2019explainable}. Post-hoc XAI methods explain an already trained model without modifying it. For example, Local Interpretable Model-agnostic Explanations (LIME)~\cite{ribeiro2016should} estimates feature importance by perturbing the input and fitting a local surrogate model to the outputs. Building on this idea, Disentangled Multimodal Explanations (DIME)~\cite{lyu2022dime} separates the contribution of each modality from that arising from their interaction, distinguishing evidence explainable by each modality independently from evidence that requires their joint consideration.

Recent benchmarks have enabled the evaluation of audio large language models (Audio LLMs) on question-answering tasks, including MuChoMusic~\cite{weck2024muchomusic}, MMAU~\cite{sakshi2025mmau}, and HumMusQA~\cite{weck2026hummusqa}. Prior work has investigated the relationship between text and audio in these models. AudioGenX~\cite{kang2025audiogenx} explores the effect of textual inputs on generated audio, MusicLIME~\cite{sotirou2025musiclime} studies the interplay between audio and lyrics, and Morais \textit{et al.}~\cite{morais2026investigating} use MM-SHAP~\cite{parcalabescu2023mm} to quantify the effect of each input stream on the output.

In this work, we introduce audioDIME, which adapts DIME to Audio LLMs to disentangle the contributions of audio, text, and their interaction. We then use masking interventions to test whether these rankings identify evidence that is sufficient and necessary
for the model's prediction. We conduct this analysis on Qwen2.5-Omni-7B~\cite{xu2025qwen} and AudioFlamingo3~\cite{ghosh2026audio} using HumMusQA~\cite{weck2026hummusqa}. DIME ranks audio segments and question words according to their contribution to the model's output. We evaluate sufficiency by retaining top-ranked features and masking the remaining features within the perturbed modality, and necessity by removing the same top-ranked features while leaving all other inputs intact. Our results indicate that audio is used primarily through its interaction with the question, rather than as an independent source of information. Code and supplementary material are available online\footnote{\url{https://fingenito.github.io/investigating-nec-suf-audioDIME-icassp2027/}}. 

\begin{figure*}[t]
\centering
\includegraphics[width=0.85\textwidth]{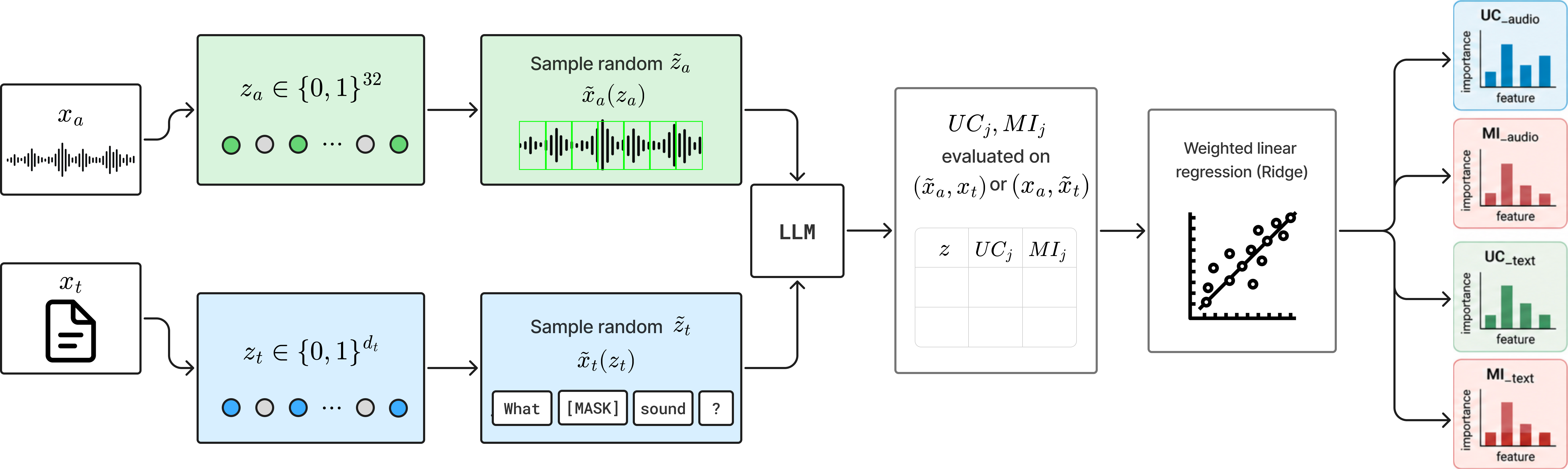}
\caption{The audioDIME pipeline. Random binary masks perturb audio or text while the other modality remains unchanged; model scores yield $UC_j$ and $MI_j$. Weighted Ridge regression yields four local feature-level explanations, one for each modality and component.}
\label{fig:audiodime-pipe}
\end{figure*}

\section{Background}
\label{sec:back}

\subsection{Explainability of Unimodal and Multimodal Features}

LIME~\cite{ribeiro2016should} explains an individual prediction by fitting a
local linear surrogate to black-box outputs obtained from perturbed inputs,
weighted by their proximity to the original instance. Its coefficients provide
feature-level importance scores. DIME~\cite{lyu2022dime} extends LIME to
multimodal models by disentangling additive unimodal contributions from
cross-modal interactions.

For a model $M$ with two inputs $(x_1,x_2)$, DIME defines the unimodal
contribution as
\begin{equation}
\begin{aligned}
UC(M)(x_1,x_2) ={}&
\mathbb{E}_{\tilde{x}_1}[M(\tilde{x}_1,x_2)]
+ \mathbb{E}_{\tilde{x}_2}[M(x_1,\tilde{x}_2)] \\
&- \mathbb{E}_{\tilde{x}_1,\tilde{x}_2}
[M(\tilde{x}_1,\tilde{x}_2)],
\end{aligned}
\end{equation}
where the first two terms capture the contribution of each modality while
averaging over the other. The multimodal interaction is then given by 
\begin{equation}
MI(M)(x_1,x_2) = M(x_1,x_2) - UC(M)(x_1,x_2).
\end{equation}
DIME applies LIME separately to $UC(M)$ and $MI(M)$ while perturbing one
modality at a time, producing unimodal and interaction attributions for both modalities.

\subsection{Audio Question Answering Models}
\label{sec:AQAM}

Audio large language models combine an audio encoder with a language model to
generate textual responses conditioned on audio and natural-language
instructions. We consider Qwen2.5-Omni-7B~\cite{xu2025qwen} and
AudioFlamingo3~\cite{ghosh2026audio}, two models based on Qwen2.5
language-model backbones.

Qwen2.5-Omni-7B is a general-purpose multimodal model that supports text,
audio, image, and video inputs. Its Thinker--Talker architecture separates
multimodal understanding and text generation from streaming speech generation;
we use only the Thinker's output logits for audio question answering. AudioFlamingo3 focuses on speech, environmental sound, and music understanding. It uses AF-Whisper, a Whisper-large-v3-derived audio encoder, and an adaptor that maps audio representations into the embedding space of a Qwen2.5-7B decoder.

\section{Method}
\label{sec:method}

This section introduces audioDIME, an audio adaptation of DIME~\cite{lyu2022dime}. We then describe how we leverage it to determine whether answers rely independently on audio and text or on their interaction. Fig.~\ref{fig:audiodime-pipe} illustrates the proposed pipeline.

\subsection{audioDIME}
\label{sec:audioDIME}

DIME's original formulation~\cite{lyu2022dime} considers models with a fixed target score,
typically the logit of a class prediction. In audio-language models, answers
are generated token by token. AudioDIME extends DIME to this setting by explaining the score assigned to each token in a greedily generated answer.

Given an audio input $x_a$ and textual prompt $x_t$, we generate a reference
answer
\begin{equation}
y_{1:K} = (y_1, \ldots, y_K).
\end{equation}
At generation step $j$, we explain the pre-softmax logit of the reference token $y_j$:
\begin{equation}
m_j(x_a, x_t) = \ell_j[y_j],
\qquad
\ell_j = F_\theta(x_a, x_t, y_{<j}),
\end{equation}
where $\ell_j$ is the vocabulary-logit vector, $y_{<j}$ is the generated prefix, and $F_\theta$ denotes the audio-language model including its language-modeling head.

We apply DIME independently to each target function $m_j$, treating $x_a$ and
$x_t$ as the two modalities. For every perturbed input
(Section~\ref{sec:masking}), we fix the reference prefix $y_{<j}$ and score
the same target token $y_j$. This isolates the effect of audio and text
perturbations on a fixed output token.

DIME decomposes each token-level target into unimodal contributions and
multimodal interaction
\begin{equation}
m_j(x_a,x_t) =
UC(m_j)(x_a,x_t) + MI(m_j)(x_a,x_t).
\end{equation}
The $UC$ term captures additive unimodal contributions, whereas $MI$ captures
their residual interaction. For brevity, in the rest of the manuscript we denote $UC(m_j)$ and $MI(m_j)$ by $UC_j$ and $MI_j$,
respectively. Applying LIME separately to both components while
perturbing one modality at a time produces four feature-level rankings
\begin{equation}
\mathcal{R}_j =
\left(
UC_{j,\mathrm{audio}},
UC_{j,\mathrm{text}},
MI_{j,\mathrm{audio}},
MI_{j,\mathrm{text}}
\right).
\end{equation}
We aggregate token-level scores into answer-level rankings. Our
multiple-choice setting yields a single-token answer ($K=1$), so teacher forcing is not required in the experiments.

\begin{figure*}[t]
\centering
\begin{minipage}[b]{0.46\linewidth}
  \centering
  \centerline{\includegraphics[width=\linewidth]{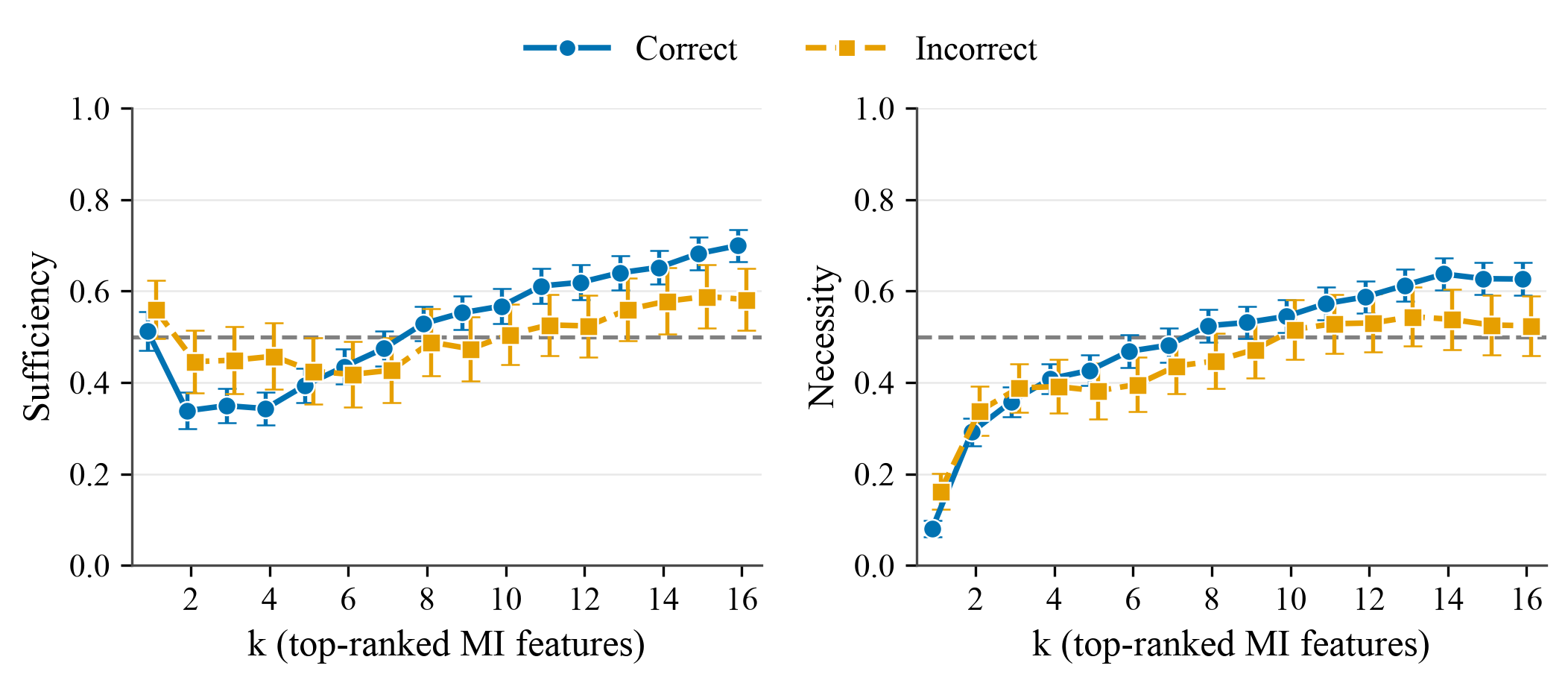}}
  \centerline{(a) Qwen2.5-Omni}
\end{minipage}
\hfill
\begin{minipage}[b]{0.45\linewidth}
  \centering
  \centerline{\includegraphics[width=\linewidth]{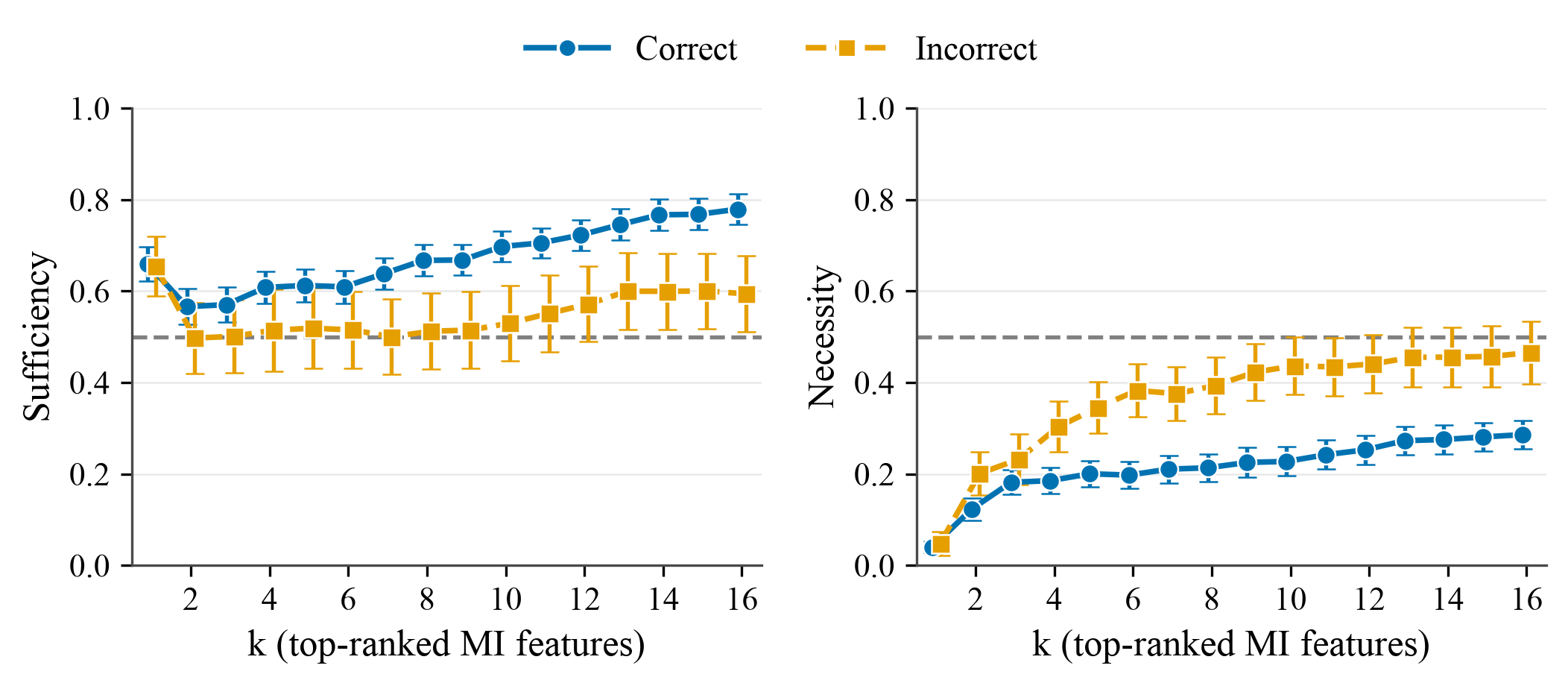}}
  \centerline{(b) AudioFlamingo3}
\end{minipage}
\caption{Sufficiency and necessity obtained by perturbing the top-$k$ audio--text features selected by the $MI$ ranking. Results are reported separately for correct (blue) and incorrect predictions (orange) under the complete condition for (a) Qwen2.5-Omni and (b) AudioFlamingo3.}
\label{fig:mi-correctness}
\end{figure*}

\subsection{Input Features Representation}
\label{sec:in_feats}

For each token-level target, audioDIME applies LIME separately
to audio and text while holding the other modality fixed, yielding
$UC_{j,\mathrm{audio}}$, $UC_{j,\mathrm{text}}$,
$MI_{j,\mathrm{audio}}$, and $MI_{j,\mathrm{text}}$.

Audio and text are represented as separate sets $d_a$ and $d_t$ of
perturbable features (Fig.~\ref{fig:audiodime-pipe}), constructed once per input instance and reused for all generated tokens. On the text side, the $d_t$ words in the input question, $w_1,\ldots,w_{d_t}$, are the perturbable features. The fixed prompt template, including task instructions, output format, and answer options, remains unchanged. 

On the audio side, following audioLIME~\cite{haunschmid2020audiolime}, we use Demucs~\cite{defossez2019music} to separate the waveform into $S_a=4$ stems: vocals, bass, drums, and other. A shared grid of $T_a=8$ segments is derived from per-stem onset candidates. Candidates within $0.75$\,s are merged by retaining the strongest onset, and the seven strongest remaining onsets define the internal boundaries. If fewer than seven remain, we iteratively bisect the longest segment until eight segments are obtained. Each source--segment pair
$f_{s,t}$ is an audio feature, yielding $d_a=S_a \times T_a=32$ features.

\subsection{Masking Strategy}
\label{sec:masking}

Each LIME~\cite{ribeiro2016should} perturbation is defined by a binary mask
over the corresponding feature space, as shown in Fig.~\ref{fig:audiodime-pipe}:
$z_a \in \{0,1\}^{32}$ for audio features and
$z_t \in \{0,1\}^{d_t}$ for question-word features. A value of $1$ retains a feature, whereas $0$ masks it. Masked words are replaced with the token \texttt{[MASK]}.

Masked audio components are omitted from the reconstruction, which sums only the retained source--segment pairs. The rest of the mixture is unchanged unless all sources are masked in the same interval, in which case it is silent. We peak-normalize the reconstructed waveform to reduce loudness differences across perturbations. The resulting inputs are denoted by
$\tilde{x}_a(z_a)$ and $\tilde{x}_t(z_t)$.

For each modality, we use $S=512$ masks: the original all-one mask and 511 masks sampled independently with each feature retained with probability $0.5$. We evaluate $UC_j$ and $MI_j$ on the perturbed pairs $(\tilde{x}_a,x_t)$ and $(x_a,\tilde{x}_t)$. Since only one modality is perturbed at a time, DIME reuses the relevant scores to compute $UC_j$ and $MI_j$, avoiding reconstruction of the full $S \times S$ score matrix.

For each target function, we first fit an unregularized linear surrogate to all features, weighted by an exponential cosine-distance kernel with bandwidth $0.25$, and rank features by the absolute coefficient times their original value. We retain the top 16 audio components and 10 question words. A final
weighted Ridge surrogate 
fitted to the retained features yields the local importances for $UC_{j,\mathrm{audio}}$,
$UC_{j,\mathrm{text}}$, $MI_{j,\mathrm{audio}}$, and
$MI_{j,\mathrm{text}}$.

\subsection{Necessity and Sufficiency}
\label{sec:necsuff}

We assess whether audioDIME rankings identify features that change the model's confidence under intervention, rather than merely correlating with its output score. We adapt the factual and counterfactual evaluation logic of
AudioGenX~\cite{kang2025audiogenx} to our multiple-choice setting. For each input condition, greedy decoding defines the reference answer. Its probability, $p_{\mathrm{orig}}$, is computed by applying softmax only to the logits of the four answer options. We evaluate answer-level rankings: $UC_{\text{audio}}$ and $UC_{\text{text}}$ separately, and a joint $MI$ ranking. For the latter, we independently normalise the absolute $MI$ attribution values within each modality by their respective maximum, then merge and sort the audio
and text features in descending order while retaining their modality labels. For each ranking, we consider the top-$k$ features, with $k \in \{1, \ldots, k_{\max}\}$. \emph{Sufficiency} retains the selected features and masks the remaining ones, whereas \emph{necessity} masks the selected features and retains the remainder. For $MI$, each operation is applied independently to every modality represented among the top-$k$ features; absent modalities remain unchanged.
Let $p_{\mathrm{suf}}$ and $p_{\mathrm{nec}}$ be the restricted-softmax probabilities of the original answer after the respective interventions, then
\begin{equation}
\mathrm{Sufficiency} =
\frac{p_{\mathrm{suf}} - p_{\mathrm{chance}}}
     {p_{\mathrm{orig}} - p_{\mathrm{chance}}},
\qquad
\mathrm{Necessity} =
\frac{p_{\mathrm{orig}} - p_{\mathrm{nec}}}
     {p_{\mathrm{orig}} - p_{\mathrm{chance}}},
\end{equation}
where $p_{\mathrm{chance}} = 0.25$.

For either metric, $1$ indicates that the original confidence advantage over chance is fully preserved or removed, respectively, whereas $0$ indicates chance-level confidence or no change. Negative values indicate the opposite effect. We use $0.5$ as the threshold for preserving or removing at least half
of this advantage, and exclude samples with $p_{\mathrm{orig}}<0.40$ to avoid unstable normalisation. Curves report the mean $\pm$ one standard error across samples at each $k$.

\section{Experiments and Results}
\label{sec:results}

\begin{figure*}[t]
  \centering
  \includegraphics[width=0.70\linewidth]{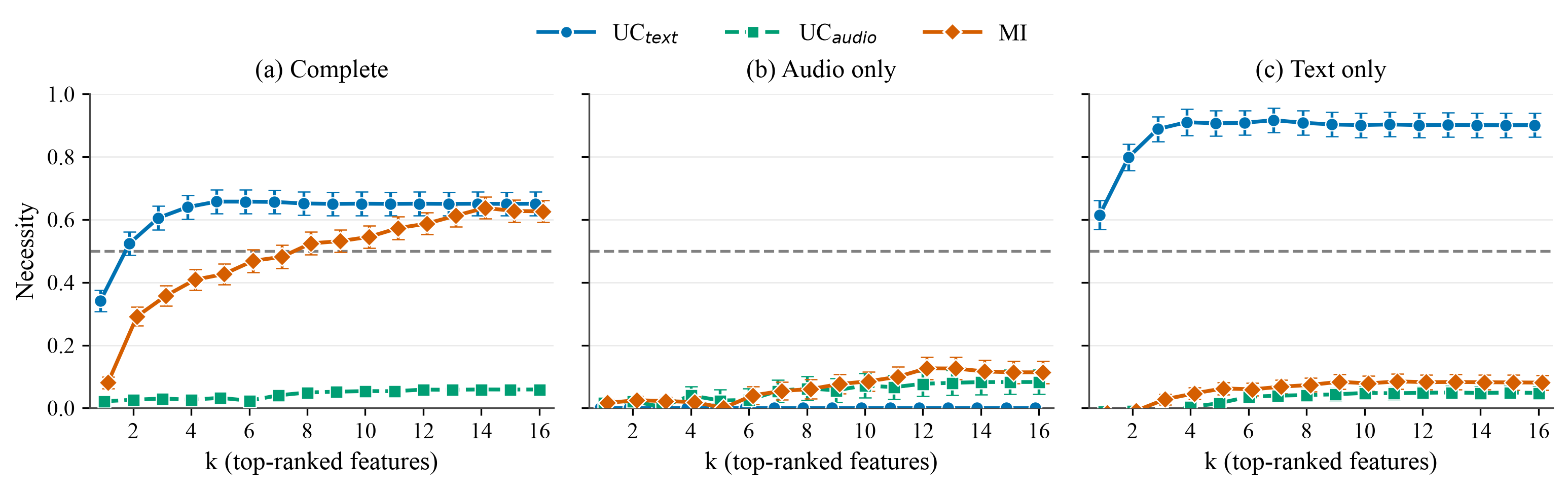}
  \vspace{-2mm}
  \caption{Necessity of top-$k$ features selected by
  $UC_{\text{text}}$, $UC_{\text{audio}}$, and $MI$ for Qwen2.5-Omni under
  the (a) \emph{complete}, (b) \emph{audio\_only}, and (c)
  \emph{text\_only} conditions. The dashed line marks the $0.5$ reference
  level.}
  \label{fig:qwen-modality}
\end{figure*}

\begin{figure*}[t]
  \centering
  \includegraphics[width=0.70\linewidth]{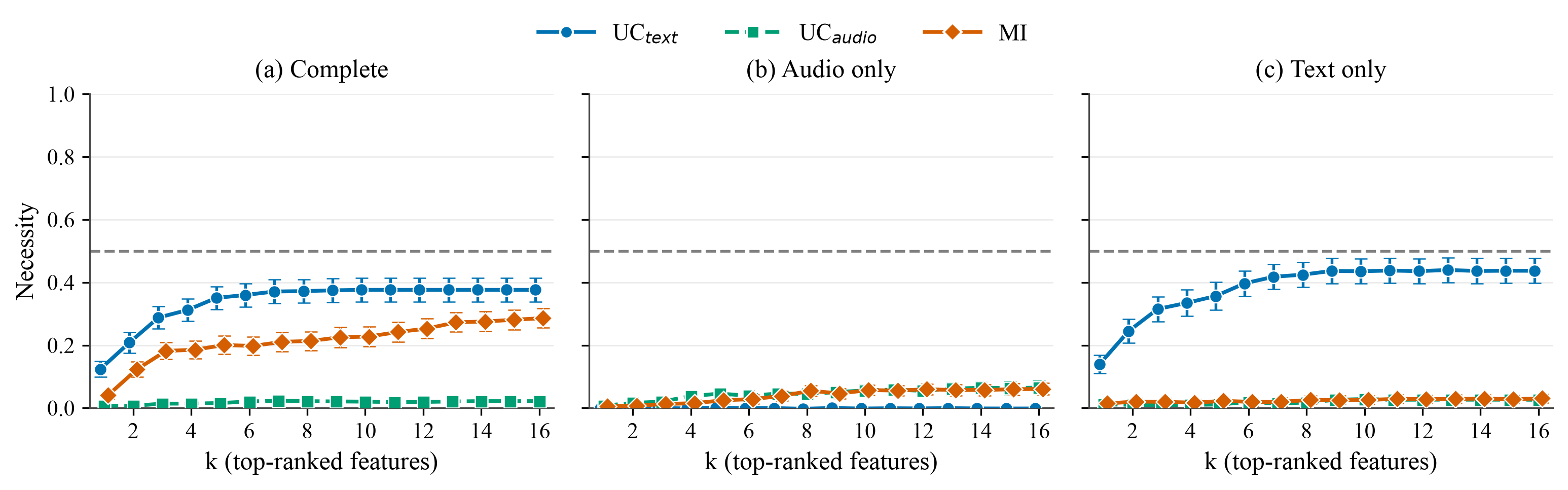}
  \vspace{-2mm}
  \caption{Necessity of top-$k$ features selected by
  $UC_{\text{text}}$, $UC_{\text{audio}}$, and $MI$ for AudioFlamingo3 under
  the (a) \emph{complete}, (b) \emph{audio\_only}, and (c)
  \emph{text\_only} conditions. The dashed line marks the $0.5$ reference
  level.}
  \label{fig:af3-modality}
\end{figure*}

This section presents the experiments in three stages. We first analyse the $MI$ ranking, then examine audio, text, and interaction contributions across the three input conditions, and finally test the pattern in a second model. For readability purposes, Figures~\ref{fig:qwen-modality} and \ref{fig:af3-modality} show only
necessity; selected sufficiency values appear in the text, full plots are provided in the supplementary material. 

\subsection{Experimental Setup}
\label{sec:exp_setup}

We evaluate necessity and sufficiency on Qwen2.5-Omni-7B~\cite{xu2025qwen} and AudioFlamingo3~\cite{ghosh2026audio}, using the same $N=320$ HumMusQA~\cite{weck2026hummusqa} questions across models and conditions. HumMusQA is a human-written music question-answering benchmark in which each question is paired with an audio clip and four answer options. We consider \emph{complete} inputs (original audio and question),
\emph{audio\_only} inputs 
(original audio and the question replaced by a single fixed placeholder token [MASK]), and \emph{text\_only} inputs (original question and a fixed, identically preprocessed white-noise clip). We set $k_{\max}=16$. An example is defined as \emph{correct} when its answer matches the ground truth under the relevant condition. AudioDIME always explains the model's predicted answer, including for incorrect predictions; thus, the correct and incorrect subsets may differ across conditions. Table~\ref{tab:accuracy} reports accuracy over the full set. Both models perform best with complete inputs, but Qwen2.5-Omni drops by $21.0$ and $25.7$ points in \emph{audio\_only} and \emph{text\_only}, respectively, compared with $5.6$ and $8.7$ points for AudioFlamingo3. This contrast motivates the
following modality-level analysis.
\begin{table}[t!]
\centering
\caption{Model accuracy (\%) by input condition.}
\label{tab:accuracy}
\small
\renewcommand{\arraystretch}{0.9}
\setlength{\tabcolsep}{4pt}
\begin{tabular}{lcc}
\toprule
Condition & Qwen2.5-Omni & AudioFlamingo3 \\
\midrule
\textit{Complete}   & 61.9 & 65.6 \\
\textit{Audio\_only} & 40.9 & 60.0 \\
\textit{Text\_only}  & 36.2 & 56.9 \\
\bottomrule
\end{tabular}
\end{table}

\subsection{Sufficiency and Necessity Across Prediction Correctness}
\label{sec:a_and_n_by_corr}

We first analyse the $MI$ ranking separately for correct and incorrect predictions to assess whether highly ranked audio--text features differ with answer correctness. Fig.~\ref{fig:mi-correctness} shows distinct patterns across the two models. For Qwen2.5-Omni, the curves are similar at small $k$, but correct samples reach higher values in both metrics as $k$ increases. For
AudioFlamingo3, sufficiency is generally higher for correct samples, whereas necessity shows the opposite pattern: incorrect samples approach $0.5$, whereas correct samples remain below $0.3$. This suggests that incorrect
AudioFlamingo3 predictions depend more strongly on a small set of features whose removal substantially reduces confidence in the original answer, motivating the following modality-specific analysis.

\subsection{Modality Contributions}
\label{sec:mod_dia}

We compare $UC_{\text{text}}$, $UC_{\text{audio}}$, and $MI$ for Qwen2.5-Omni under the \textit{complete}, \textit{audio-only}, and \textit{text-only} conditions. For each ranking, $k$ denotes the number of top-ranked features.
In the \textit{complete} condition (Fig.~\ref{fig:qwen-modality}(a)), $UC_{\text{text}}$ has the highest necessity and is highly sufficient ($\approx 1.0$). Conversely, $UC_{\text{audio}}$ is sufficient ($\approx 0.82$) but rarely necessary ($\approx 0.06$ at $k=16$): masking selected audio features has little effect when text is available. The necessity of $MI$ increases with $k$, reaching $\approx 0.63$ at $k=16$, comparable to $UC_{\text{text}}$ and substantially higher than $UC_{\text{audio}}$; its sufficiency reaches $\approx 0.69$.
The single-modality conditions contextualise this result. In the \textit{audio-only} condition (Fig.~\ref{fig:qwen-modality}(b)), $UC_{\text{text}}$ has necessity $0.0$ and sufficiency $1.0$. $MI$ and $UC_{\text{audio}}$ have similarly low necessity, although $MI$ is slightly higher at $k=16$ ($\approx 0.12$ versus $\approx 0.08$), while $UC_{\text{audio}}$ is more sufficient ($\approx 0.73$ versus $\approx 0.64$). In the \textit{text-only} condition (Fig.~\ref{fig:qwen-modality}(c)), $UC_{\text{text}}$ reaches necessity $\approx 0.90$ and sufficiency $\approx 1.28$. Since sufficiency is normalized by the chance-adjusted probability of the original input, values above $1.0$ mean that the sufficiency perturbation assigns the original answer a higher probability than the unperturbed input. In contrast, $MI$ and $UC_{\text{audio}}$ have necessity below $0.1$, despite sufficiency close to $1.0$. These high values do not indicate informative audio or interaction features: they arise because the question remains intact while fixed-noise audio, and potentially unselected features of the absent modality, are left unchanged. The low $MI$ necessity in both single-modality conditions therefore suggests that its stronger necessity in the complete condition requires informative audio and text jointly.

\subsection{Cross-Model Consistency}
\label{sec:cross_val}
We repeat the analysis with AudioFlamingo3 to assess whether the Qwen2.5-Omni patterns generalise. As shown in Fig.~\ref{fig:af3-modality}, AudioFlamingo3 follows the same qualitative pattern, although it retains substantially higher accuracy when either modality is removed (Table~\ref{tab:accuracy}).
In the \emph{complete} condition, necessity is $UC_{\text{text}}\approx0.38$, $MI\approx0.29$, and $UC_{\text{audio}}\approx0.02$. Thus, $MI$ remains more than an order of magnitude higher than $UC_{\text{audio}}$, but accounts for less of the text necessity than in Qwen2.5-Omni.
In the \emph{audio\_only} condition, $MI$ closely follows $UC_{\text{audio}}$: at $k{=}16$, their sufficiency is $\approx0.87$ and $\approx0.90$, and their necessity is $\approx0.07$ and $\approx0.05$, respectively. This replicates the audio-only collapse observed for Qwen2.5-Omni. In the \emph{text\_only} condition, however, $MI$ remains close to $UC_{\text{audio}}$ rather than $UC_{\text{text}}$: its necessity is $\approx0.03$, compared with $\approx0.02$ for $UC_{\text{audio}}$ and $\approx0.44$ for $UC_{\text{text}}$. This gap is larger than for Qwen2.5-Omni.
Overall, both models show the same asymmetry: \(MI\) has substantial necessity when both modalities are available, follows \(UC_{\text{audio}}\) when text is removed, and remains close to \(UC_{\text{audio}}\) when audio is removed. This pattern holds despite their differing robustness to modality removal. The latter difference may reflect AudioFlamingo3’s audio-focused training and AF-Whisper-based encoder, but further investigation is needed.

\section{Conclusion}
\label{sec:conclusions}

We investigated whether audio-language models rely on audio or text when answering music-related questions. Using audioDIME, we assessed the necessity and sufficiency of audio, text, and audio--text interaction features in Qwen2.5-Omni and AudioFlamingo3. In both models, audio features are often sufficient but rarely necessary, whereas interaction features show necessity close to that of text. These results suggest that audio often contributes jointly with the question rather than as an independently necessary signal. Future work will extend this analysis to open-ended generation and alternative audio perturbations.

\vfill\pagebreak
\bibliographystyle{IEEEbib}
\bibliography{strings,refs}

\end{document}